\pdfoutput=1
\documentclass[11pt]{article}

\usepackage[margin=1in]{geometry}
\usepackage{setspace}
\usepackage[T1]{fontenc}
\usepackage[utf8]{inputenc}
\usepackage{amsmath,amssymb}
\usepackage{graphicx}
\usepackage{booktabs}
\usepackage{tabularx}
\usepackage{array}
\usepackage{microtype}
\usepackage{xurl}
\usepackage{caption}
\usepackage{placeins}
\usepackage[hidelinks]{hyperref}


\title{High-density EEG during imagined and executed vocalization and writing of Chinese strokes and English letters}
\author{
  Huang Jinfeng$^{1,5}$, Kangqiao Liu$^{2,4}$, Li Zhongjie$^{3}$, and Jin Yongdong$^{1,*}$\\[0.5em]
  \small $^{1}$Guangdong Key Laboratory of Biomedical Measurements and Ultrasound Imaging,\\
  \small School of Biomedical Engineering, Shenzhen University Medical School, Shenzhen University,\\
  \small 518060, P.R. China\\
  \small $^{2}$School of Science, Xihua University, Chengdu, 610039, China\\
  \small $^{3}$School of Automation, Northwestern Polytechnical University,\\
  \small No.1 Dongxiang Road, Chang'an District, Xi'an, 710129, Shaanxi, China\\
  \small $^{4}$Key Laboratory of High Performance Scientific Computation, Xihua University, Chengdu, 610039, China\\
  \small $^{5}$BCI Research Institute, NeuralEcho Technology Co., Ltd., Beijing, China\\
  \small $^{*}$Correspondence should be addressed to Jin Yongdong (\texttt{ydjin@szu.edu.cn}).
}
\date{}

\begin{document}

\maketitle

\begin{abstract}
Non-invasive communication brain-computer interfaces require EEG datasets that link internally generated communication with overt symbolic actions. We present a high-density EEG dataset from 30 healthy, right-handed, native Chinese-speaking adults who performed imagined and executed vocalization and writing tasks involving four Chinese strokes and four English letters. EEG was recorded using a 128-channel SynAmps 2 RT system at 1,000 Hz during eight runs per participant. The factorial design crossed task mode, action type, script system and token identity, yielding 32 event-coded conditions and 15,360 task events. The dataset includes original Neuroscan recordings, BIDS-compatible BrainVision data, three EEGLAB preprocessing derivatives and subject-level machine-learning exports with hierarchical trial labels. Technical validation assessed event-code integrity, derivative completeness, label consistency and held-out decoding across nine task definitions. These data support investigations of communication-related EEG, cross-script symbolic processing, hierarchical decoding, preprocessing effects and subject-independent generalization.
\end{abstract}

\section{Background \& Summary}

Brain-computer interfaces (BCIs) provide a route for translating neural activity into communication and control signals, and non-invasive EEG remains attractive because it is portable, low-cost, and temporally precise.\textsuperscript{1,2,3,4} Communication-oriented BCIs increasingly aim to move beyond simple cursor or motor-control outputs toward decoding complex, high-level cognitive processes such as speech, reading, handwriting, and other symbolic actions. While invasive work has shown that handwriting-related neural activity can support high-performance text communication in people with paralysis,\textsuperscript{5,6} non-invasive EEG resources that jointly sample imagined and executed vocalization and writing across different linguistic systems remain comparatively sparse.

Public EEG resources have had a major effect on reproducible BCI research, especially for motor imagery and benchmark classification.\textsuperscript{7,8,9,10,11} Reading and language resources such as ZuCo and ChineseEEG have similarly supported analyses of natural reading, semantic representation, and neural decoding.\textsuperscript{12,13,14,15} Recent imagined-speech, inner-speech, semantic-concept and Chinese speech-intention EEG datasets, including Chisco, have begun to address communication imagery and language-related BCI targets more directly.\textsuperscript{16,17,18,19} However, these resources usually emphasize one major paradigm or linguistic operation. A dataset that crosses task modes (imagery versus execution), action types (vocalization versus writing), and symbol systems (Chinese strokes versus English letters) can support comparative analyses of overlapping and separable neural representations during language-related symbolic actions.

Here we describe the NeuralEcho MACS (Multi-condition Alphabetic and Character Symbols) dataset, a communication-related high-density EEG resource acquired collaboratively by Tianjin University, Shenzhen University and NeuralEcho Technology Co., Ltd. from 30 healthy, right-handed, native Chinese-speaking adults. The experimental design crossed four factors: task mode, action type, script system and token identity. Task mode comprises imagery (MI) and execution (ME), and action type comprises vocalization (the legacy data label \path{read}) and writing (\path{write}). Script system comprises Chinese strokes (CN) and English letters (EN), and token identity comprises four Chinese stroke names (heng, shu, pie and na) and four English letters (a, b, c and d). The MI and ME abbreviations are retained from the acquisition labels and apply to both action types. This design produced 32 semantically labelled event conditions and a hierarchical label structure that can be reassembled into binary, four-class, eight-class or full-condition decoding targets.

The NeuralEcho MACS dataset is organized to support both neuroscience and machine-learning applications. Raw vendor files are preserved, BIDS-compatible BrainVision files and metadata support interoperable sharing, EEGLAB derivatives facilitate mechanistic event-related potential (ERP) and time-frequency analyses, and by-subject exports support computational modeling pipelines. This layered release follows Findable, Accessible, Interoperable and Reusable (FAIR) and EEG-BIDS data-sharing principles, allowing reuse from minimally processed EEG or from standardized, label-rich derivatives.\textsuperscript{21,22,23}

Technical validation was designed to verify data integrity and reusable signal content rather than to promote a new classifier. We checked BIDS file completeness, event-code consistency, derivative export completeness, label consistency and by-subject array shapes. We also ran held-out decoding analyses across three preprocessing/export versions, four neural decoding baselines, nine task definitions and two split families. These analyses showed that the coarse MI-versus-ME distinction produced the clearest validation signal under the tested settings, while script- and token-level tasks were more challenging. The validation results therefore define practical reference baselines and boundaries for representation analyses and multi-level BCI decoding using this dataset.

\section{Methods}

\subsection{Participants and ethics}

Thirty healthy adults (15 females and 15 males; mean age, $24.7 \pm 3.4$ years; median, 24.5 years; range, 19--30 years) participated in the experiment. All participants were right-handed native Chinese speakers with normal or corrected-to-normal vision and reported no history of psychiatric or neurological disorders. The study protocol was approved by the Ethics Committee of Tianjin University. An approval document was issued, but no approval number was assigned. Written informed consent, including consent for de-identified data sharing, was obtained from all participants before the experiment.

\subsection{Experimental design}

The experimental paradigm was designed to elicit EEG activity associated with imagined and executed symbolic communication. Each of the 30 participants completed eight recording runs. Each run contained 64 task trials, yielding 240 runs and 15,360 trials across the cohort. The task crossed four dimensions: task mode (imagery [MI] or execution [ME]), action type (vocalization or writing), script system (Chinese [CN] or English [EN]) and token identity. The Chinese stroke tokens were heng, shu, pie and na; the English tokens were a, b, c and d. Combining these factors yielded 32 condition combinations (Table~\ref{tab:event-codes}).

Task instructions distinguished the four mode--action combinations. During imagined-vocalization trials (\path{MI_read}), participants imagined pronouncing the displayed item one or two times without producing overt speech. During executed-vocalization trials (\path{ME_read}), they pronounced the item aloud once. During imagined-writing trials (\path{MI_write}), participants imagined the movement sequence required to write the displayed item, whereas during executed-writing trials (\path{ME_write}) they traced the prompted stroke or letter with a finger on the tabletop; the trajectory itself was not recorded. The legacy label \path{read} is retained in filenames and event metadata for compatibility, but it denotes the vocalization task rather than silent visual reading.

\begin{figure}[!htbp]
\centering
\includegraphics[width=\textwidth,height=0.86\textheight,keepaspectratio]{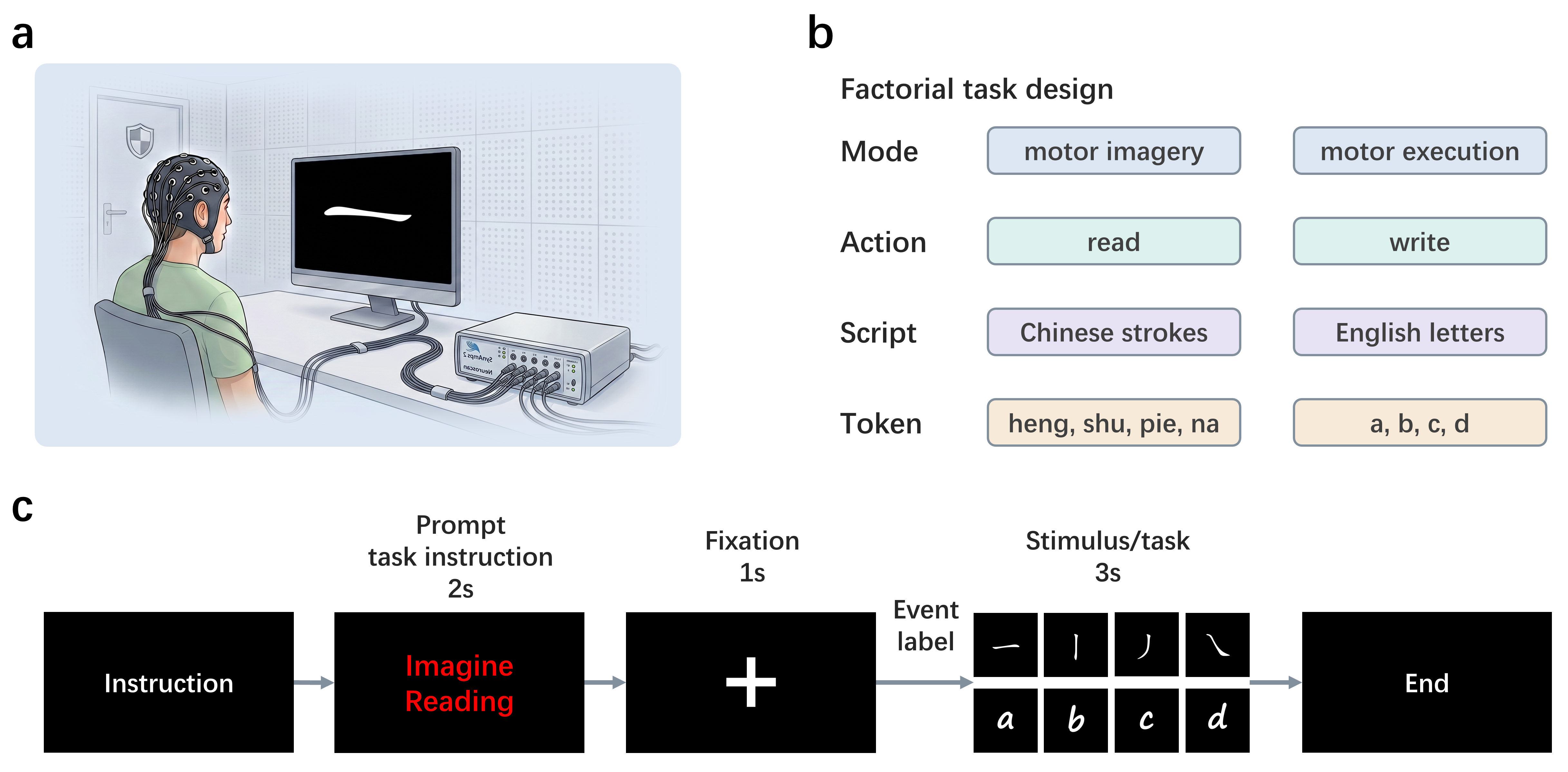}
\caption{Main experimental setup and task structure. \textbf{a}, Schematic of the shielded-room recording configuration, including stimulus display, 128-channel EEG cap, SynAmps 2 RT amplifier and synchronized event triggers. \textbf{b}, Factorial design crossing task mode, action type, script system and token identity to generate 32 event-coded conditions. \textbf{c}, Representative visual stimuli used for cues, Chinese stroke symbols and English letters, together with single-trial timing and semantic event annotation used to align EEG samples with downstream labels.}
\label{fig:experimental-setup}
\end{figure}

A standard trial comprised a 2-s instruction/prompt stage, a 1-s fixation stage and a 3-s stimulus-presentation and task-performance stage. A parallel-port event marker was recorded synchronously with the EEG at task-stimulus onset. Visual stimuli and experimental paradigms were presented on a standard LCD monitor using Psychtoolbox-3.\textsuperscript{20} Stage-level descriptions are provided in the dataset README. Exact event onsets and sample indices are reported in the BIDS \path{events.tsv} files, enabling temporally precise modeling without reconstructing timing from the narrative description. The recording arrangement, stimulus material and event-label logic are summarized in Figure~\ref{fig:experimental-setup}.

\begin{table}[htbp]
\centering
\caption{Event codes used for the 32 task conditions.}
\label{tab:event-codes}
\small
\begin{tabular}{@{}>{\centering\arraybackslash}m{0.11\textwidth}>{\centering\arraybackslash}m{0.10\textwidth}>{\centering\arraybackslash}m{0.14\textwidth}>{\centering\arraybackslash}m{0.14\textwidth}>{\centering\arraybackslash}m{0.15\textwidth}>{\centering\arraybackslash}m{0.15\textwidth}@{}}
\toprule
Token & Script & Imagery read/\allowbreak speak & Imagery write & Execution read/\allowbreak speak & Execution write \\
\midrule
a & EN & 131 & 51 & 132 & 52 \\
b & EN & 141 & 61 & 142 & 62 \\
c & EN & 151 & 71 & 152 & 72 \\
d & EN & 161 & 81 & 162 & 82 \\
heng & CN & 91 & 11 & 92 & 12 \\
shu & CN & 101 & 21 & 102 & 22 \\
pie & CN & 111 & 31 & 112 & 32 \\
na & CN & 121 & 41 & 122 & 42 \\
\bottomrule
\end{tabular}
\end{table}

\subsection{EEG acquisition}

Continuous high-density EEG signals were acquired using a 128-channel SynAmps 2 RT system (Neuroscan, USA), controlled with CURRY 7 software, at a sampling rate of 1,000 Hz. An online 50-Hz notch filter was applied to attenuate power-line interference. The recording montage comprised 124 channels typed as EEG (122 scalp electrodes and two mastoid reference channels, M1 and M2), two electrooculography (EOG) channels (VEOG and HEOG) and one hardware trigger channel, for 127 recorded channels.

Channel names and spatial coordinates were standardized during data conversion using a common montage template derived from the deposited \path{127cn.csv} file. Coordinates are expressed in millimetres using the EEGLAB anterior--left--superior coordinate convention. The template montage is repeated in each participant folder and should not be interpreted as digitized participant-specific electrode positions. Although auxiliary and non-scalp channels (VEOG, HEOG, M1, M2 and Trigger) are preserved in the raw and BIDS-formatted data, they were excluded when generating the machine-learning derivatives, resulting in standardized 122-channel scalp EEG arrays.

\subsection{BIDS conversion and metadata}

The raw Neuroscan \path{.cnt} recordings and associated vendor sidecar files (\path{.dap}, \path{.rs3}) were systematically structured into an EEG-BIDS-compatible dataset format. BIDS and EEG-BIDS frameworks provide a standardized directory structure and metadata convention for neuroimaging and electrophysiological data.\textsuperscript{22,23} MNE-BIDS (v0.17.0) was used for the conversion process, adhering to BIDS Version 1.7.0.\textsuperscript{24}

The dataset root directory includes \path{dataset_description.json}, \path{participants.tsv}/\path{participants.json}, and \path{task-comm_events.json}. Each participant's data are stored in a dedicated directory (\path{sub-01} to \path{sub-30}), containing one session folder (\path{ses-exp1}) with the respective eight EEG runs. The raw continuous EEG data were converted to BrainVision format (\path{.vhdr}, \path{.vmrk}, \path{.eeg}). Accompanying metadata files include \path{channels.tsv}, \path{events.tsv}, \path{scans.tsv}, \path{electrodes.tsv}, \path{coordsystem.json}, and run-specific EEG sidecar JSON files.

The event metadata preserve both the original numeric hardware trigger values and the semantic \path{trial_type} labels. The \path{trial_type} annotations follow a hierarchical \path{mode_action_script_token} nomenclature (e.g., \path{MI_read_CN_heng} or \path{ME_write_EN_d}), supporting comprehensive downstream multi-level decoding.

\subsection{Data preprocessing and machine-learning exports}

Continuous BIDS-compatible BrainVision files were imported into EEGLAB for standard preprocessing.\textsuperscript{25} To support downstream applications ranging from mechanistic ERP analyses to deep learning-based BCI decoding, we implemented a modular workflow and generated three preprocessing pipelines.

All three pipelines shared a common foundation: non-scalp auxiliary channels (e.g., VEOG, HEOG, M1, M2, Trigger) were excluded, and the continuous EEG data were resampled to 250 Hz. A low-pass filter of 45 Hz and a 49--51 Hz notch filter were applied. Epochs were extracted from -0.25 s to 3.0 s relative to the stimulus event marker. To avoid single-trial epoch time-axis distortion, events were epoched at the session level before being split into token-level trials. Baseline correction was not applied in these derivatives, allowing task-specific baselines to be selected during downstream analyses.

The specific divergence of the three pipelines is defined as follows:

\begin{itemize}
  \item \textbf{\path{basic_filter} pipeline:} A minimally processed version intended to preserve signal morphology. It applied a 0.5 Hz high-pass filter but did not apply CleanLine, Artifact Subspace Reconstruction (ASR), bad-channel interpolation, or average re-referencing.
  \item \textbf{\path{stable} pipeline:} Designed for standard neuroscientific and mechanistic analyses. It applied a 0.5 Hz high-pass filter followed by CleanLine line-noise removal.\textsuperscript{26} It incorporated comprehensive artifact attenuation using the \path{clean_rawdata} plugin, including bad-channel spherical interpolation, Artifact Subspace Reconstruction (ASR) burst correction,\textsuperscript{27} and average re-referencing. ASR provides data-driven attenuation of transient high-amplitude artifacts while retaining usable continuous EEG segments.\textsuperscript{27}
  \item \textbf{\path{ml_conservative} pipeline:} A machine-learning-oriented conservative version. The high-pass filter was lowered to 0.1 Hz to retain slow-wave features. Although bad-channel detection, spherical interpolation, and average re-referencing were applied, ASR burst correction was not applied, reducing the risk that strong activity related to imagined or executed vocalization and writing would be attenuated as artifact.
\end{itemize}

For the \path{stable} and \path{ml_conservative} workflows, event-retention percentages were calculated and runs below 70\% were flagged for quality control. The automatic exclusion option was disabled for the released workflow; therefore, the 70\% threshold was not used by that workflow to reject runs.

For computational modeling, the preprocessed token-level EEGLAB epochs from each pipeline were additionally exported into a standardized subject-level format. Each participant's data were structured as a multidimensional array, accompanied by metadata to facilitate decoding analyses without requiring trigger re-parsing.

\section{Data Records}

\begin{figure}[!htbp]
\centering
\includegraphics[width=\textwidth,height=0.86\textheight,keepaspectratio]{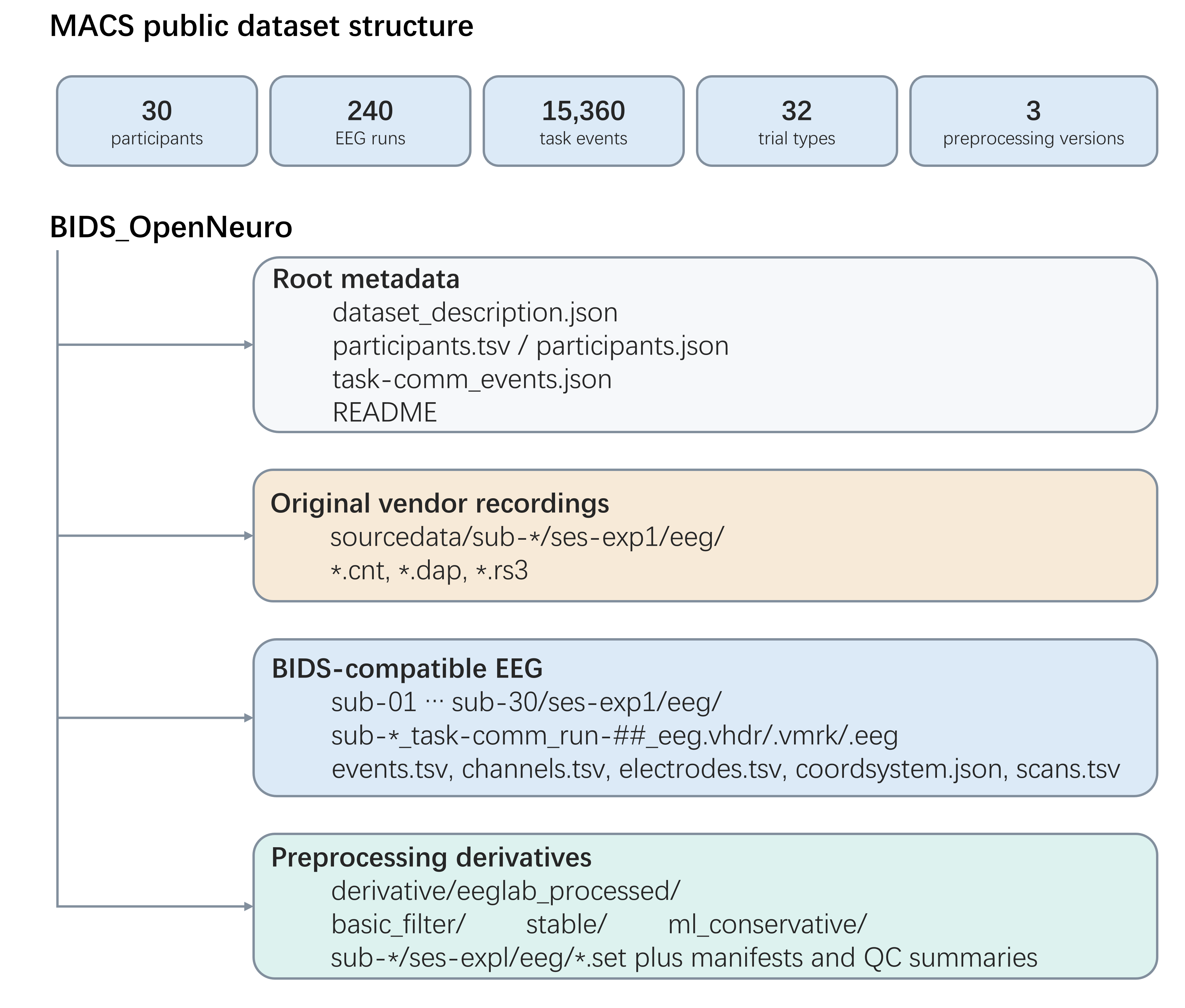}
\caption{Public dataset file structure. Schematic of the deposited OpenNeuro/BIDS release tree. Repeated participant and run folders are collapsed for readability. The release preserves root-level metadata, original Neuroscan vendor files, BIDS-compatible BrainVision EEG records, EEGLAB preprocessing derivatives and machine-learning exports.}
\label{fig:data-structure}
\end{figure}

The complete dataset has been deposited in OpenNeuro\textsuperscript{28} under accession \path{ds008465} (version 1.0.0; \url{https://doi.org/10.18112/openneuro.ds008465.v1.0.0}). Following FAIR and EEG-BIDS data-sharing principles,\textsuperscript{21,23} the repository comprises root metadata and three interlinked data families (Figure~\ref{fig:data-structure}).

The three data families are defined as follows:

\begin{itemize}
  \item \textbf{Raw and BIDS-compatible EEG (\path{sourcedata} and \path{BIDS_OpenNeuro}):} This family includes the original Neuroscan recordings (\path{.cnt}, \path{.dap}, \path{.rs3}) and the BIDS-standardized BrainVision files (\path{.vhdr}, \path{.vmrk}, \path{.eeg}). The BIDS directory contains 30 subject folders (\path{sub-01} to \path{sub-30}). The \path{events.tsv} files comprehensively document 15,360 valid task events annotated with 32 semantic \path{trial_type} labels.
  \item \textbf{EEGLAB preprocessing derivatives (\path{derivatives/eeglab_preprocessed}):} This family contains epoched \path{.set} files corresponding to the three preprocessing versions: \path{basic_filter}, \path{stable} and \path{ml_conservative}. The version directories contain participant-level \path{.set} files together with available run-level quality-control and retention summaries.
  \item \textbf{Machine-learning exports (\path{derivatives/machine_learning_exports}):} This derivative contains subject-specific arrays for each preprocessing pipeline, organized under \path{basic_filter}, \path{stable} and \path{ml_conservative}. Each version contains extracted EEG arrays, redundant integer labels for the token hierarchy, aligned channel and timing metadata, and an extraction summary.
\end{itemize}

\section{Technical Validation}

\subsection{BIDS and event completeness}

Structural file-level checks confirmed that the BIDS root directory contains the expected 30 participants, with eight runs per participant, yielding 240 run-level EEG records. Each run-level \path{events.tsv} file reliably contains 64 events, culminating in 15,360 total task events. The events files accurately capture the onset, duration, value, \path{trial_type}, and sample fields. Both the numeric value and semantic \path{trial_type} columns preserve the precise mapping from hardware acquisition triggers to hierarchical semantic labels.

Channel-level metadata were verified using \path{channels.tsv} and the associated EEG sidecar JSON files. The metadata document a 1,000-Hz continuous recording frequency and a 50-Hz power-line frequency. The dataset contains 127 recorded channels: 124 channels typed as EEG, including 122 scalp electrodes and the M1/M2 mastoid channels, two EOG channels and one hardware trigger channel. A common template montage is supplied for all participants.

\subsection{Derivative completeness and label consistency}

For the machine-learning exports (\path{basic_filter}, \path{stable} and \path{ml_conservative}), the metadata extraction summaries confirmed 30 subject folders in each preprocessing version. The \path{basic_filter} and \path{ml_conservative} exports each contain 15,360 trials, with a consistent subject-level array shape of 512 trials $\times$ 122 channels $\times$ 813 time points. The deposited \path{stable} export contains 13,749 trials, with subject-level trial counts ranging from 64 to 512 trials and a consistent 122-channel $\times$ 813-time-point signal shape. This deposited trial count should not be interpreted as automatic enforcement of the 70\% quality-control warning threshold in the released workflow. No event-type mismatches were detected in the inspected metadata files.

Aggregated by \path{trial_type} in the BIDS \path{events.tsv} files, the 32 condition combinations contain 464--496 events across the cohort. This distribution follows the task-family counterbalancing in the released event tables: \path{MI_read} and \path{ME_write} conditions each contribute 496 events per token condition, whereas \path{MI_write} and \path{ME_read} conditions each contribute 464 events per token condition. The minor class imbalance is retained and documented in the labels; analyses should therefore use the provided label arrays rather than assuming a perfectly balanced class distribution. Additionally, the preprocessing workflow includes a documented event-label correction for \path{sub-01} to address duplicate adjacent numeric markers. Custom pipelines from the raw BIDS data can replicate this alignment by following the provided preprocessing scripts.

\subsection{Held-out decoding checks}

As a secondary validation of reusable signal content, we executed a decoding matrix using four representative neural-network baselines: EEGNet,\textsuperscript{29} a graph neural network (GNN) for spatial relationships,\textsuperscript{30} the NetTraST Conv1D+Transformer architecture for temporal sequence modeling,\textsuperscript{31} and a custom Three-Encoder architecture. General deep-learning practices for EEG decoding followed established guidelines.\textsuperscript{32} The evaluation covered nine hierarchical task definitions (Table~\ref{tab:decoding-tasks}) under within-subject and between-subject train/test split families. The theoretical chance levels were 50.0\% for binary, 25.0\% for four-class and 12.5\% for eight-class tasks.\textsuperscript{33} These values are technical-validation baselines rather than optimized model-comparison claims.

The complete matrix comprised 216 cells (three preprocessing versions $\times$ four models $\times$ nine tasks $\times$ two split families). Within-subject evaluations used participant-wise stratified 80:20 trial splits. Between-subject evaluations used 24 participants for training and six non-overlapping held-out participants (S03, S13, S18, S21, S26 and S29) for testing. A fixed random seed of 42 was used. Each model was trained using a fixed recipe and evaluated at the final epoch; no validation set, early stopping, nested cross-validation or test-selected epoch was used. Balanced accuracy was the primary summary metric. For the custom Three-Encoder between-subject cells, subject-wise channel standardization used label-free statistics calculated from each held-out participant because no participant-specific training observations were available. Those cells are therefore transductive and should not be interpreted as fully inductive deployment estimates.

\begin{table}[htbp]
\centering
\caption{Task definitions used for decoding-based technical validation.}
\label{tab:decoding-tasks}
\footnotesize
\begin{tabularx}{\textwidth}{@{}>{\raggedright\arraybackslash}p{0.16\textwidth}>{\raggedright\arraybackslash}p{0.22\textwidth}>{\raggedright\arraybackslash}p{0.12\textwidth}>{\raggedright\arraybackslash}X>{\centering\arraybackslash}p{0.10\textwidth}@{}}
\toprule
\textbf{Task} & \textbf{Subset} & \textbf{Target} & \textbf{Classes} & \textbf{Chance level} \\
\midrule
\path{mode_mi_vs_me} & All exported trials & Mode & MI, ME & 0.500 \\
\path{script_mi} & Mode == MI & Script & CN, EN & 0.500 \\
\path{script_me} & Mode == ME & Script & CN, EN & 0.500 \\
\path{token_mi_cn} & Mode == MI \& Script == CN & Token & heng, shu, pie, na & 0.250 \\
\path{token_mi_en} & Mode == MI \& Script == EN & Token & a, b, c, d & 0.250 \\
\path{token_me_cn} & Mode == ME \& Script == CN & Token & heng, shu, pie, na & 0.250 \\
\path{token_me_en} & Mode == ME \& Script == EN & Token & a, b, c, d & 0.250 \\
\path{token8_mi} & Mode == MI & Script \& Token & CN\_heng\ldots CN\_na, EN\_a\ldots EN\_d (8 classes) & 0.125 \\
\path{token8_me} & Mode == ME & Script \& Token & CN\_heng\ldots CN\_na, EN\_a\ldots EN\_d (8 classes) & 0.125 \\
\bottomrule
\end{tabularx}
\end{table}

\begin{figure}[!htbp]
\centering
\includegraphics[width=\textwidth,height=0.68\textheight,keepaspectratio]{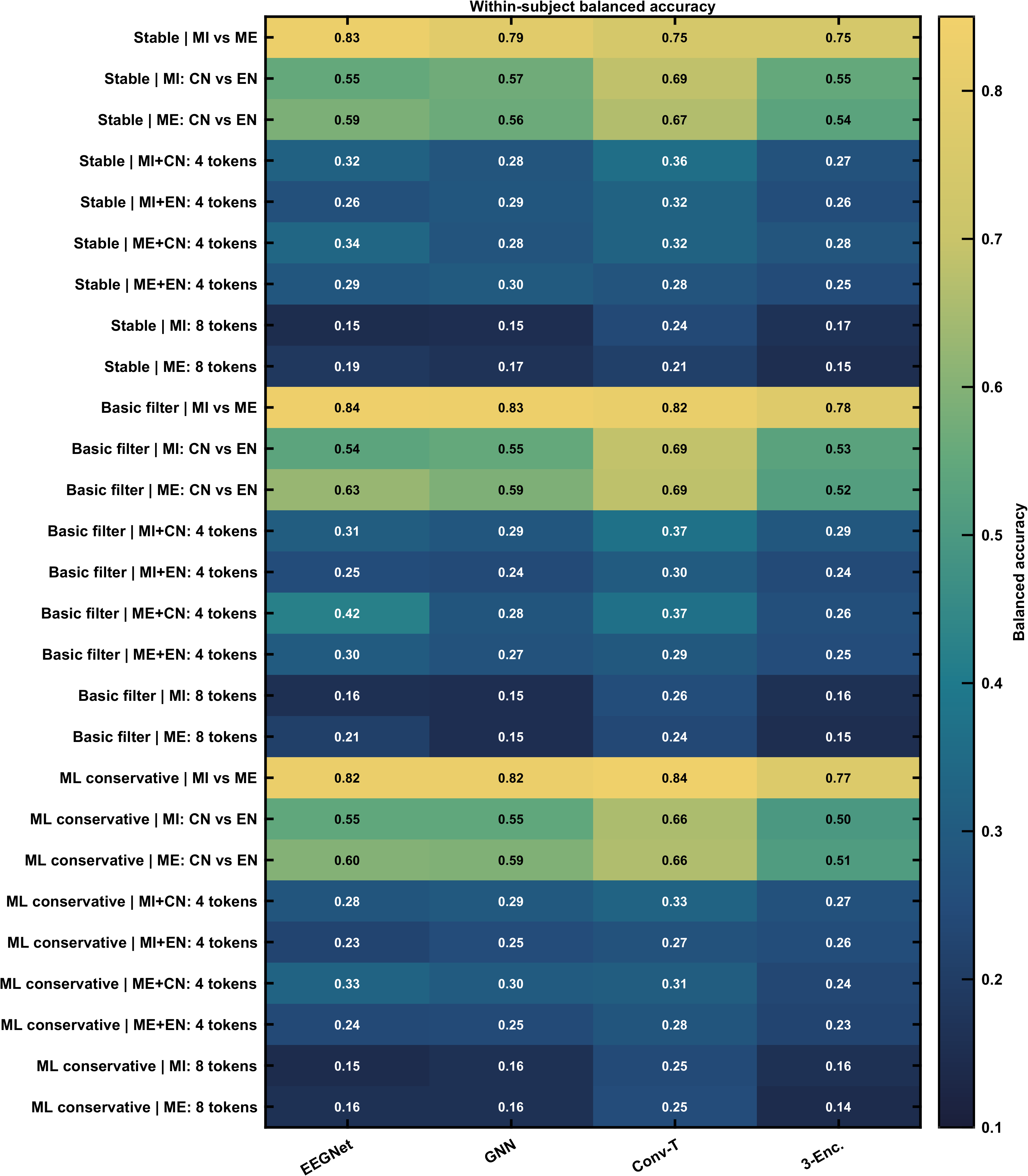}
\caption{Within-subject validation baseline. Heatmap showing balanced accuracy across three preprocessing pipelines, four baseline models and nine task definitions for fixed within-subject train/test splits.}
\label{fig:within-subject-heatmap}
\end{figure}

\begin{figure}[!htbp]
\centering
\includegraphics[width=\textwidth,height=0.68\textheight,keepaspectratio]{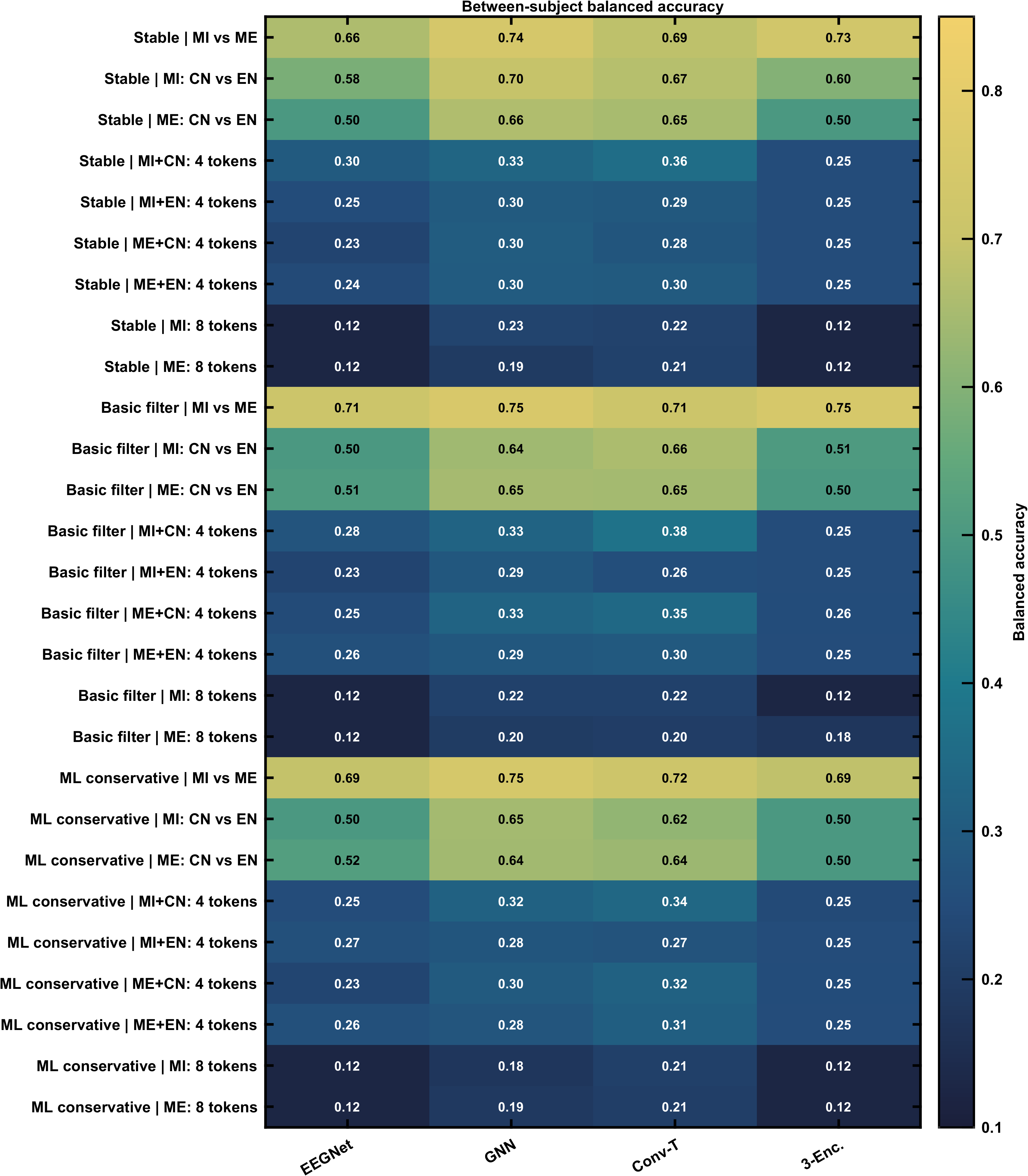}
\caption{Between-subject validation baseline. Heatmap showing balanced accuracy across three preprocessing pipelines, four baseline models and nine task definitions for a fixed participant-disjoint train/test split.}
\label{fig:between-subject-heatmap}
\end{figure}

\begin{figure}[!htbp]
\centering
\includegraphics[width=\textwidth,height=0.60\textheight,keepaspectratio]{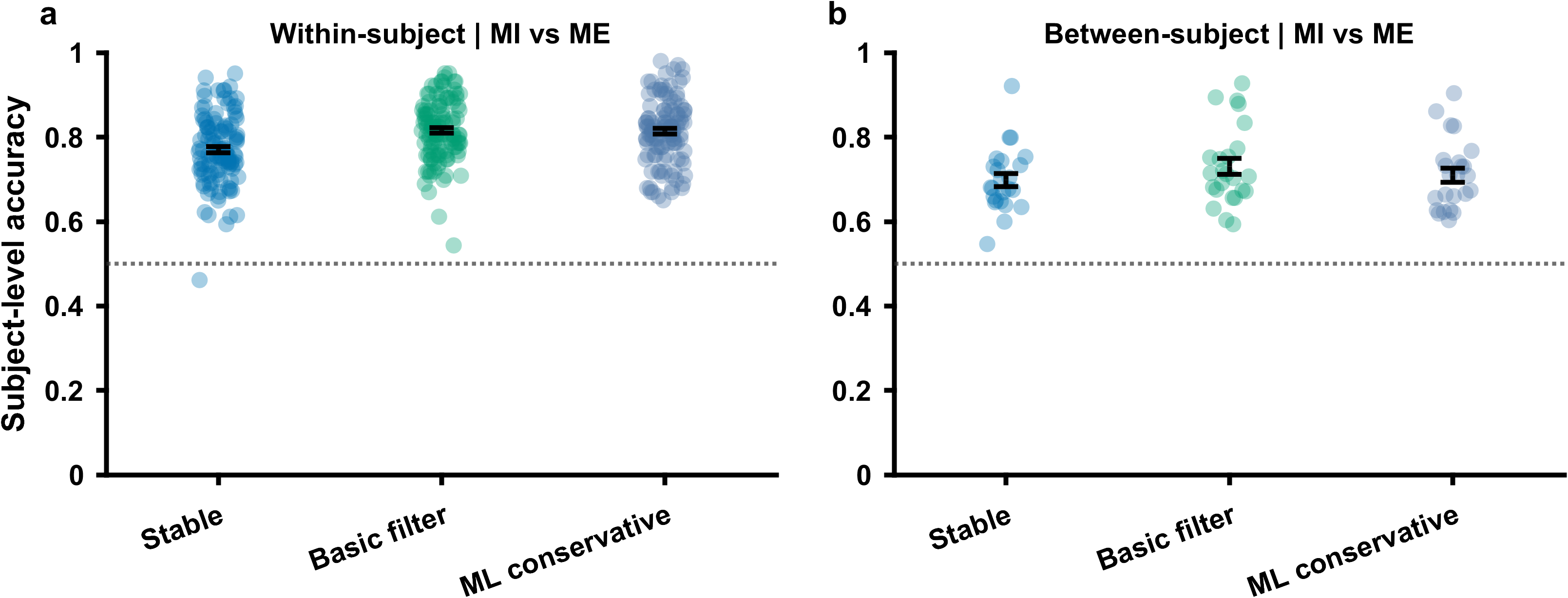}
\caption{Subject-level variation in imagery versus execution (MI vs. ME) decoding. Scatter plots show individual participant accuracies across the three preprocessing versions for within-subject and between-subject evaluations.}
\label{fig:subject-mode-variance}
\end{figure}

Overall decoding performance indicated that the coarse task-mode distinction (MI versus ME) provided the clearest reference signal under the tested settings (Figures~\ref{fig:within-subject-heatmap} and~\ref{fig:between-subject-heatmap}). The highest within-subject balanced accuracy for MI versus ME was 84.0\% (NetTraST Conv1D+Transformer on the \path{ml_conservative} export), whereas the highest between-subject value was 75.5\% (GNN on the \path{basic_filter} export). Subject-level variation for the binary mode task provides an additional view of across-participant consistency (Figure~\ref{fig:subject-mode-variance}).

\FloatBarrier

\begin{figure}[!htbp]
\centering
\includegraphics[width=\textwidth,height=0.62\textheight,keepaspectratio]{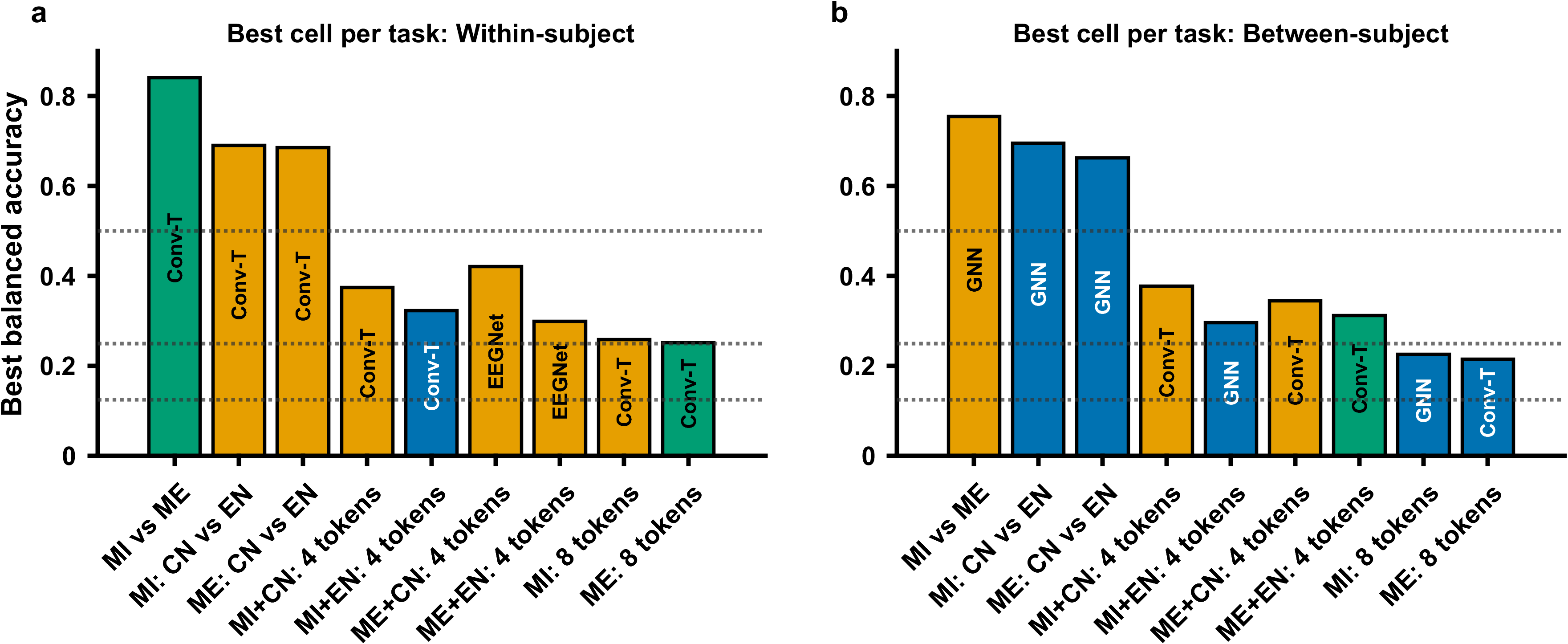}
\caption{Reference decoding values by task family. Bar charts summarize the maximum balanced accuracy observed across the baseline matrix for within-subject (a) and between-subject (b) splits. Dotted lines indicate the theoretical chance levels for binary, four-class and eight-class tasks. Values are descriptive maxima rather than inferential comparisons.}
\label{fig:best-task-split}
\end{figure}

\begin{figure}[!htbp]
\centering
\includegraphics[width=\textwidth,height=0.68\textheight,keepaspectratio]{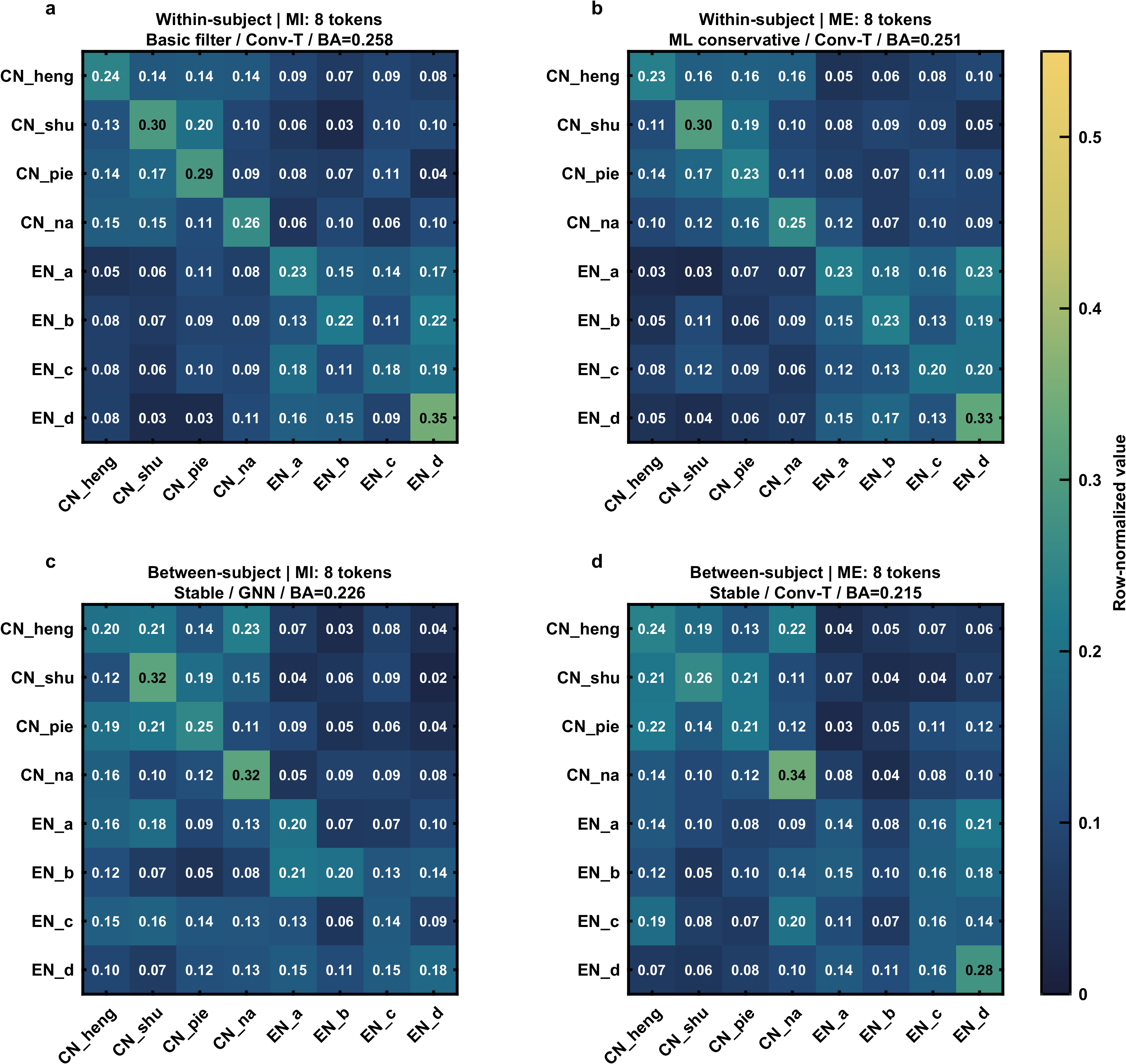}
\caption{Token-level error structure in eight-class decoding. Row-normalized confusion matrices illustrate prediction distributions for the eight-class symbol decoding tasks across representative splits and preprocessing pipelines.}
\label{fig:token8-confusions}
\end{figure}

Script-level tasks (CN versus EN) were more challenging but numerically exceeded their theoretical chance level in the tested settings, with a highest between-subject balanced accuracy of 69.5\% (GNN on the \path{stable} export). Token-identity decoding was more difficult: the highest four-class value was 42.1\%, and the highest eight-class value was 25.8\% (Figure~\ref{fig:best-task-split}). Row-normalized confusion matrices for the eight-class predictions (Figure~\ref{fig:token8-confusions}) show the distribution of token-level errors. Because no inferential test against chance was performed, these descriptive values should not be interpreted as statistical evidence of above-chance decoding.\textsuperscript{33}

\FloatBarrier

\begin{table}[htbp]
\centering
\caption{Reference decoding cells by validation task family.}
\label{tab:best-decoding-cells}
\scriptsize
\begin{tabularx}{\textwidth}{@{}>{\raggedright\arraybackslash}p{0.15\textwidth}>{\raggedright\arraybackslash}p{0.18\textwidth}>{\raggedright\arraybackslash}p{0.12\textwidth}>{\raggedright\arraybackslash}p{0.13\textwidth}>{\raggedright\arraybackslash}X>{\centering\arraybackslash}p{0.10\textwidth}>{\centering\arraybackslash}p{0.07\textwidth}@{}}
\toprule
\textbf{Task family} & \textbf{Data version} & \textbf{Split} & \textbf{Task} & \textbf{Method} & \textbf{Balanced acc.} & \textbf{Chance} \\
\midrule
\mbox{\texttt{mode\_binary}} & \mbox{\texttt{ml\_conservative}} & Within-subject & \path{mode_mi_vs_me} & Conv1D+\allowbreak Transformer & 84.0\% & 50.0\% \\
\mbox{\texttt{script\_binary}} & \mbox{\texttt{stable}} & Between-subject & \path{script_mi} & GNN & 69.5\% & 50.0\% \\
\mbox{\texttt{token4}} & \mbox{\texttt{basic\_filter}} & Within-subject & \path{token_me_cn} & EEGNet & 42.1\% & 25.0\% \\
\mbox{\texttt{token8}} & \mbox{\texttt{basic\_filter}} & Within-subject & \path{token8_mi} & Conv1D+\allowbreak Transformer & 25.8\% & 12.5\% \\
\bottomrule
\end{tabularx}
\end{table}

Pipeline effects varied across task, model and split combinations, and no preprocessing version was consistently best in the cell-level results. Supplementary Figures~\ref{fig:supp-mean-ba} and~\ref{fig:supp-delta} provide the original descriptive summaries of mean balanced accuracy and preprocessing differences relative to the \path{stable} version. Because the task families differ in class count and theoretical chance level, these aggregate visualizations should not be interpreted as inferential evidence for a global pipeline ranking. The preprocessing version should be selected according to the intended analysis, such as minimally altered morphology, artifact-attenuated mechanistic analysis or conservative machine-learning feature extraction.

\section{Usage Notes}

The hierarchical label structure is central to reuse of this dataset. For coarse binary decoding, the mode (MI vs. ME) or action type (vocalization [\path{read}] vs. writing [\path{write}]) labels provide natural targets. For cross-linguistic analyses, the script label (CN vs. EN) separates Chinese stroke and English letter conditions. Fine-grained symbolic decoding can use the token label, with Chinese strokes and English letters either pooled (\path{script_token}) or analyzed separately. Retaining the full \path{trial_type} label as metadata can facilitate post-hoc checks for class composition and potential confounding factors.

For machine-learning applications, the evaluation split should align with the intended scientific claim. Within-subject splits estimate participant-specific decoding feasibility, whereas participant-disjoint between-subject splits provide a more conservative estimate of subject-independent performance. New analyses should fit normalization, scaling and model-selection procedures using training data only. The Three-Encoder between-subject baseline in this descriptor is an explicitly disclosed exception because it uses label-free held-out-participant statistics for subject-wise standardization and is therefore transductive.

For mechanistic investigations, including ERP and time-frequency analyses, the BIDS-formatted BrainVision files or the EEGLAB preprocessing derivatives under \path{derivatives/eeglab_preprocessed} provide access to event arrays and spatial channel metadata. Because baseline correction was omitted during preprocessing, ERP analyses should apply task-appropriate baselines after selecting epoch windows.

Deep-learning feature extraction or secondary analyses can select the \path{basic_filter}, \path{stable}, or \path{ml_conservative} NumPy arrays according to the desired balance between automated artifact rejection and signal preservation. Because the technical validation did not identify a universally superior derivative, secondary analyses should report the chosen preprocessing pipeline.

The scope and boundaries of the dataset should also be considered. The cohort consists of healthy, right-handed, native Chinese-speaking adults; the data should not be interpreted as clinical communication profiles. The symbol set is restricted to four basic Chinese strokes and four English letters, which does not encompass the full kinematic or semantic space of natural handwriting, alphabetic spelling, or continuous speech. The provided baselines represent offline validation and do not establish real-time, closed-loop BCI performance. Token-level decoding remains a challenging reference target in this release.

The executed-vocalization condition involved overt speech and may therefore include speech-related craniofacial electromyographic activity. Users should not interpret \path{ME_read} as a silent-reading condition, and action-specific analyses should consider artifact-control strategies appropriate for overt vocalization.

\section{Data Availability}

The NeuralEcho MACS dataset generated and analyzed in this study is deposited in OpenNeuro\textsuperscript{28} under accession \path{ds008465}, version 1.0.0, with the assigned DOI \url{https://doi.org/10.18112/openneuro.ds008465.v1.0.0}.

The deposited record includes the original Neuroscan acquisition files (\path{.cnt}, \path{.dap} and \path{.rs3}), BIDS-compatible BrainVision EEG data, EEGLAB preprocessing derivatives under \path{derivatives/eeglab_preprocessed} and subject-level machine-learning exports under \path{derivatives/machine_learning_exports}. The dataset is released under the Creative Commons CC0 1.0 Universal public-domain dedication.

\section{References}

\begin{enumerate}
  \item Wolpaw, J. R. et al. Brain-computer interfaces for communication and control. Clinical Neurophysiology 113, 767-791 (2002). \url{https://doi.org/10.1016/S1388-2457(02)00057-3}
  \item Lotte, F. et al. A review of classification algorithms for EEG-based brain-computer interfaces: a 10 year update. Journal of Neural Engineering 15, 031005 (2018). \url{https://doi.org/10.1088/1741-2552/aab2f2}
  \item Caiado, F. \& Ukolov, A. The history of brain-computer interfaces development. Medicine in Novel Technology and Devices 25, 100353 (2025). \url{https://doi.org/10.1016/j.medntd.2025.100353}
  \item Wei, H.-L., Guo, Y., He, F. \& Zhao, Y. EEG Signal Processing Techniques and Applications---2nd Edition. Sensors 25, 805 (2025). \url{https://doi.org/10.3390/s25030805}
  \item Willett, F. R., Avansino, D. T., Hochberg, L. R., Henderson, J. M. \& Shenoy, K. V. High-performance brain-to-text communication via handwriting. Nature 593, 249-254 (2021). \url{https://doi.org/10.1038/s41586-021-03506-2}
  \item Xu, G. et al. Decoding Handwriting Trajectories from Intracortical Brain Signals for Brain-to-Text Communication. Advanced Science 12, e05492 (2025). \url{https://doi.org/10.1002/advs.202505492}
  \item Cho, H. et al. EEG datasets for motor imagery brain-computer interface. GigaScience 6, 1-8 (2017). \url{https://doi.org/10.1093/gigascience/gix034}
  \item Kaya, M. et al. A large electroencephalographic motor imagery dataset for electroencephalographic brain computer interfaces. Scientific Data 5, 180211 (2018). \url{https://doi.org/10.1038/sdata.2018.211}
  \item Lee, M. H. et al. EEG dataset and OpenBMI toolbox for three BCI paradigms: an investigation into BCI illiteracy. GigaScience 8, giz002 (2019). \url{https://doi.org/10.1093/gigascience/giz002}
  \item Gwon, D. et al. Review of public motor imagery and execution datasets in brain-computer interfaces. Frontiers in Human Neuroscience 17, 1134869 (2023). \url{https://doi.org/10.3389/fnhum.2023.1134869}
  \item Shuqfa, Z., Lakas, A. \& Belkacem, A. N. Increasing accessibility to a large brain-computer interface dataset: curation of PhysioNet EEG motor movement/imagery dataset for decoding and classification. Data in Brief 54, 110181 (2024). \url{https://doi.org/10.1016/j.dib.2024.110181}
  \item Hollenstein, N. et al. ZuCo, a simultaneous EEG and eye-tracking resource for natural sentence reading. Scientific Data 5, 180291 (2018). \url{https://doi.org/10.1038/sdata.2018.291}
  \item Mou, X. et al. ChineseEEG: A Chinese linguistic corpora EEG dataset for semantic alignment and neural decoding. Scientific Data 11, 548 (2024). \url{https://doi.org/10.1038/s41597-024-03398-7}
  \item Chen, S. et al. ChineseEEG-2: An EEG Dataset for Multimodal Semantic Alignment and Neural Decoding during Reading and Listening. arXiv:2508.04240 (2025). \url{https://doi.org/10.48550/arXiv.2508.04240}
  \item Feng, X., Feng, X., Qin, B. \& Liu, T. Aligning Semantic in Brain and Language: A Curriculum Contrastive Method for Electroencephalography-to-Text Generation. IEEE Transactions on Neural Systems and Rehabilitation Engineering 31, 3874-3883 (2023). \url{https://doi.org/10.1109/TNSRE.2023.3314642}
  \item Zhang, Z. et al. Chisco: An EEG-based BCI dataset for decoding of imagined speech. Scientific Data 11, 1265 (2024). \url{https://doi.org/10.1038/s41597-024-04114-1}
  \item Nieto, N. et al. Thinking out loud, an open-access EEG-based BCI dataset for inner speech recognition. Scientific Data 9, 52 (2022). \url{https://doi.org/10.1038/s41597-022-01147-2}
  \item Wilson, G. H. et al. An EEG-based BCI dataset of semantic concepts for imagination and perception tasks. Scientific Data 10, 386 (2023). \url{https://doi.org/10.1038/s41597-023-02287-9}
  \item He, S. et al. CIRE: A Chinese EEG dataset for decoding speech intention modulated by prosodic emotion. Scientific Data 12, 1664 (2025). \url{https://doi.org/10.1038/s41597-025-05957-y}
  \item Brainard, D. H. The Psychophysics Toolbox. Spatial Vision 10, 433-436 (1997). \url{https://doi.org/10.1163/156856897X00357}
  \item Wilkinson, M. D. et al. The FAIR Guiding Principles for scientific data management and stewardship. Scientific Data 3, 160018 (2016). \url{https://doi.org/10.1038/sdata.2016.18}
  \item Gorgolewski, K. J. et al. The brain imaging data structure, a format for organizing and describing outputs of neuroimaging experiments. Scientific Data 3, 160044 (2016). \url{https://doi.org/10.1038/sdata.2016.44}
  \item Pernet, C. R. et al. EEG-BIDS, an extension to the brain imaging data structure for electroencephalography. Scientific Data 6, 103 (2019). \url{https://doi.org/10.1038/s41597-019-0104-8}
  \item Appelhoff, S. et al. MNE-BIDS: Organizing electrophysiological data into the BIDS format and facilitating their analysis. Journal of Open Source Software 4, 1896 (2019). \url{https://doi.org/10.21105/joss.01896}
  \item Delorme, A. \& Makeig, S. EEGLAB: an open source toolbox for analysis of single-trial EEG dynamics including independent component analysis. Journal of Neuroscience Methods 134, 9-21 (2004). \url{https://doi.org/10.1016/j.jneumeth.2003.10.009}
  \item Bigdely-Shamlo, N., Mullen, T., Kothe, C., Su, K. M. \& Robbins, K. A. The PREP pipeline: standardized preprocessing for large-scale EEG analysis. Frontiers in Neuroinformatics 9, 16 (2015). \url{https://doi.org/10.3389/fninf.2015.00016}
  \item Chang, C. Y., Hsu, S. H., Pion-Tonachini, L. \& Jung, T. P. Evaluation of Artifact Subspace Reconstruction for automatic EEG artifact removal. IEEE Transactions on Biomedical Engineering 67, 1114-1121 (2020). \url{https://doi.org/10.1109/TBME.2019.2930186}
  \item Markiewicz, C. J. et al. The OpenNeuro resource for sharing of neuroscience data. eLife 10, e71774 (2021). \url{https://doi.org/10.7554/eLife.71774}
  \item Lawhern, V. J. et al. EEGNet: a compact convolutional neural network for EEG-based brain-computer interfaces. Journal of Neural Engineering 15, 056013 (2018). \url{https://doi.org/10.1088/1741-2552/aace8c}
  \item Zhong, P., Wang, D. \& Miao, C. EEG-based emotion recognition using regularized graph neural networks. IEEE Transactions on Affective Computing 13, 1290-1301 (2022). \url{https://doi.org/10.1109/TAFFC.2020.2994159}
  \item Gallo, I. \& Corchs, S. Thinking is like processing a sequence of spatial and temporal words. In \textit{2024 International Joint Conference on Neural Networks (IJCNN)} 1--8 (IEEE, 2024). \url{https://doi.org/10.1109/IJCNN60899.2024.10650922}
  \item Schirrmeister, R. T. et al. Deep learning with convolutional neural networks for EEG decoding and visualization. Human Brain Mapping 38, 5391-5420 (2017). \url{https://doi.org/10.1002/hbm.23730}
  \item Combrisson, E. \& Jerbi, K. Exceeding chance level by chance: The caveat of theoretical chance levels in brain signal classification and statistical assessment of decoding accuracy. Journal of Neuroscience Methods 250, 126-136 (2015). \url{https://doi.org/10.1016/j.jneumeth.2015.01.010}
\end{enumerate}

\section{Author Contributions}

Huang Jinfeng designed the study, converted the data to BIDS, generated the derivatives and drafted the manuscript. Li Zhongjie collected the EEG data. Kangqiao Liu performed the validation analyses. Jin Yongdong supervised the research and revised the manuscript. All authors reviewed and approved the final manuscript.

\section{Competing Interests}

Huang Jinfeng is affiliated with NeuralEcho Technology Co., Ltd., which supported this work. The remaining authors declare no competing interests.

\section{Acknowledgements}

We thank Tianjin University and Shenzhen University for providing laboratory facilities.

\section{Funding}

This work was supported by NeuralEcho Technology Co., Ltd.; no grant number was assigned.

\clearpage
\phantomsection
\addcontentsline{toc}{section}{Supplementary Materials}
\setcounter{figure}{0}
\renewcommand{\thefigure}{S\arabic{figure}}
\renewcommand{\theHfigure}{S\arabic{figure}}

\begingroup
\singlespacing
\setlength{\parskip}{0pt}
\begin{center}
  {\LARGE Supplementary Materials\par}
  \vspace{0.9em}
  {\large Supplementary figures for the NeuralEcho MACS dataset\par}
\end{center}
\endgroup
\vspace{1.0em}

\begin{figure}[!htbp]
\centering
\includegraphics[width=\textwidth,height=0.35\textheight,keepaspectratio]{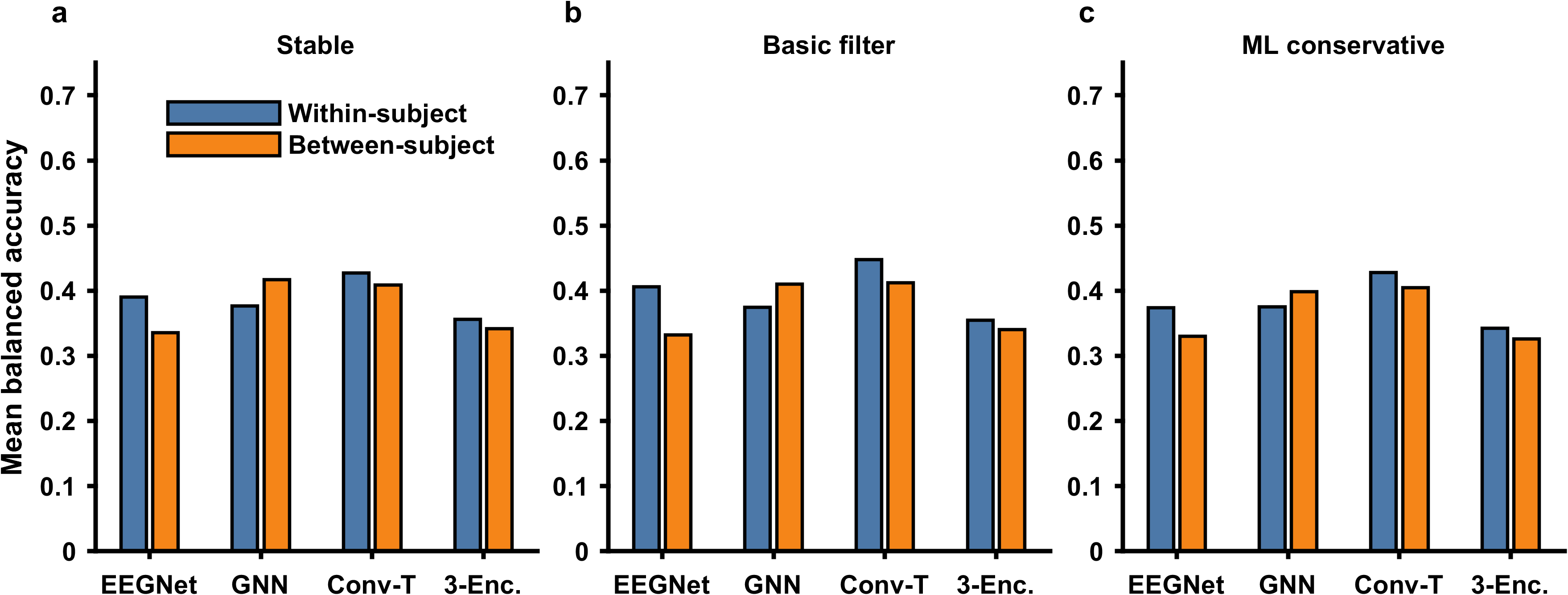}
\caption{Mean balanced accuracy across dataset versions, baseline methods, and split families.}
\label{fig:supp-mean-ba}
\vspace{1.2em}
\end{figure}

\begin{figure}[!htbp]
\centering
\includegraphics[width=\textwidth,height=0.35\textheight,keepaspectratio]{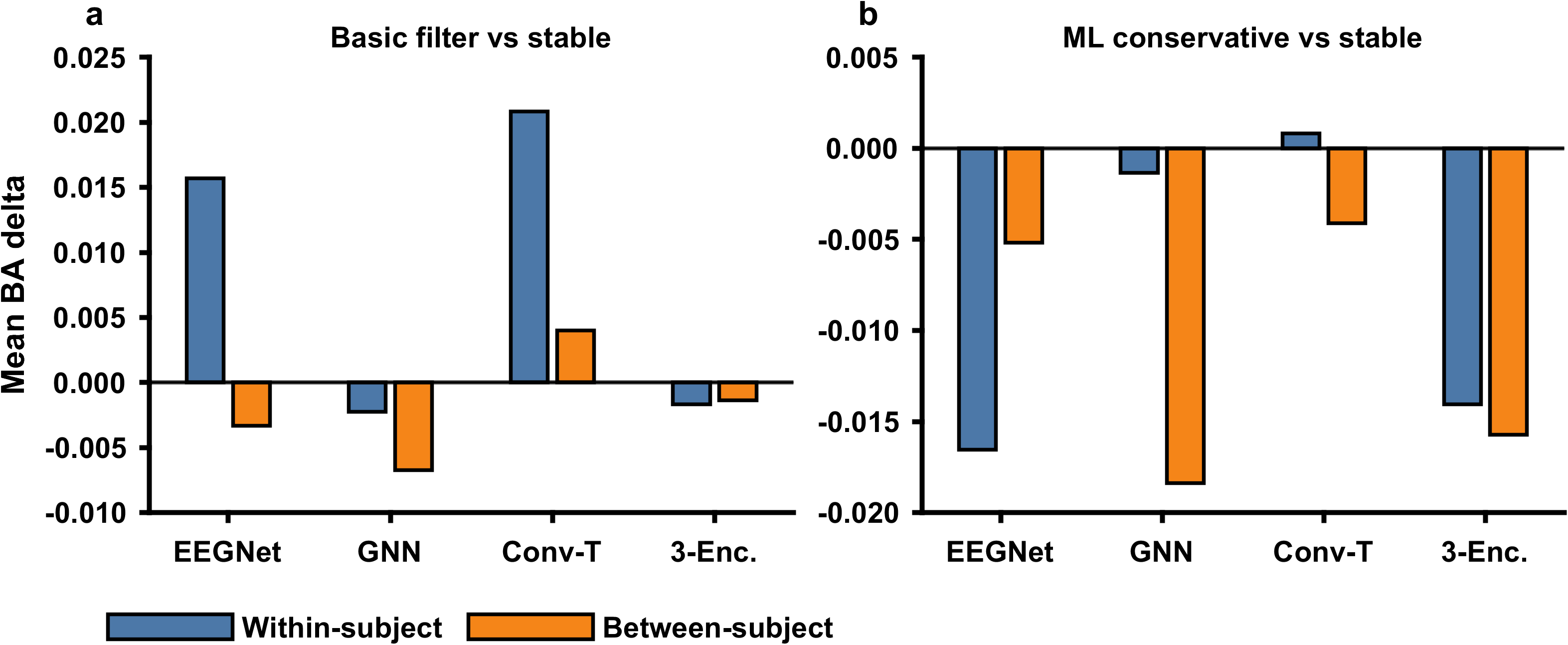}
\caption{Preprocessing effects relative to the \texttt{stable} preprocessing version. Mean balanced-accuracy changes for \texttt{basic\_filter} and \texttt{ml\_conservative} relative to \texttt{stable}, separated by validation split and classifier baseline.}
\label{fig:supp-delta}
\end{figure}

\end{document}